\documentclass[12pt,nofootinbib,preprint,
noshowkeys,noshowpacs,longbibliography,aps,prd,superscriptaddress,tightenlines,floatfix]{revtex4-2}
\usepackage[colorlinks=true,linktocpage=true,linkcolor=darkblue,citecolor=red,urlcolor=darkblue,hyperfootnotes=true]{hyperref}
\usepackage{amsmath,amsfonts,amsthm,amssymb}
\usepackage{graphics,graphicx}
\usepackage{color}
\usepackage{orcidlink}
\definecolor{darkblue}{RGB}{0,0,196}
\definecolor{darkgreen}{RGB}{0,120,0}
\newcommand{\mathcolorbox}[2]{\colorbox{ 1}{$\displaystyle  2$}}
\newcommand{\hlfancy}[2]{\sethlcolor{ 1}\hl{ 2}}

\newcommand{\R}{\mathbb R}

\newcommand{\bk}{\mathbf k}

\def\beq{\begin{eqnarray}}
\def\eeq{\end{eqnarray}}

\begin{document}
\preprint{}
    \title{Fractional transport and L\'evy-stable noise in relativistic hydrodynamics}  
    \author{Rajeev Singh\orcidlink{0000-0001-5855-4039}}
    \email{rsingh@itp.uni-frankfurt.de}
    \affiliation{Institut f$\ddot{u}$r Theoretische Physik, Goethe University, Max-von-Laue-Straße 1, D-60438 Frankfurt am Main, Germany}
    \author{Máté Csanád\orcidlink{0000-0002-3154-6925}}
    \email{csanad@elte.hu}
    \affiliation{ELTE Eötvös Loránd University, Pázmány Péter sétány 1/A, Budapest, H-1117, Hungary}
	\date{\today} 
	\bigskip
    \bigskip
\begin{abstract}
We present a linear phenomenological description of relativistic hydrodynamic fluctuations that involve fractional spatial transport and symmetric L\'evy-stable noise. In this approach, the dissipative and stochastic contributions are included via the fluxes of the conserved quantities, ensuring that the total charges are preserved in each case under the given boundary conditions. The approach separates the spatial transport exponent $\alpha$ from the noise stability index $a$. The fractional propagation is responsible for the relaxation of the disturbances, while the forcing law determines the statistical behavior of their amplitudes. Near a homogeneous neutral background, we find the charge, shear, and sound modes together with their evolution kernels. Furthermore, the relaxation of charge and shear scales as $|\mathbf{k}|^\alpha$, whereas that of sound changes from weakly damped propagation when $\alpha>1$ to overdamped infrared dynamics when $\alpha<1$, with coefficient-dependent behavior occurring at $\alpha=1$. 
In the Gaussian sector, we obtain a spatially filtered flux covariance that reproduces a specified local quadratic equilibrium measure.
For stable forcing with $a<2$, we calculate the characteristic functions and functionals at finite spatial resolution and construct observables by means of fractional moments and codifference. In the Bjorken expanding background, the evolution of charge fluctuations separates out geometric dilution, fractional relaxation, initial-state memory, and the accumulated noise. Our construction gives explicit benchmarks for the study of anomalous transport and heavy-tailed fluctuations within a single framework.
\end{abstract}
\date{\today}
\maketitle
\newpage
\tableofcontents
\newpage
\section{Introduction and physical motivation}
\label{sec:intro}
The theory of relativistic hydrodynamics connects the microscopic dynamics of many-body systems to the macroscopic evolution of conserved quantities such as energy, momentum, and charge~\cite{Teaney:2009qa,Schafer:2009dj,Schlichting:2016sqo,Martinoia:2024hip}. Because of its effectiveness in describing the collective behavior of matter created in heavy-ion collisions, it has become a key method for investigating the properties of strongly interacting matter~\cite{Heinz:2013th,Gale:2013da,Braun-Munzinger:2015hba,Arslandok:2023utm}. The conservation laws dictate the form of the evolution equations, whereas the constitutive relations describe how the medium transports disturbances and moves toward local equilibrium. Fluctuations also provide an additional ingredient for the description. They indicate the statistical variations of the hydrodynamic fields and are able to contain information regarding both the initial state and the fluid evolution~\cite{Kovtun:2012rj,Basar:2024srd,Braun-Munzinger:2026krf}. There then arises a \textit{fundamental question} when the spatial transport is nonlocal or the fluctuation distributions have broad tails: how can these features be included while at the same time preserving conservation and ensuring that their physical consequences remain distinct?

In traditional fluctuating hydrodynamics, dissipative currents are related to stochastic sources through equilibrium fluctuation-dissipation relation. The relativistic approach developed by Kapusta, M\"uller, and Stephanov provided a framework for investigating these fluctuations and their effects on rapidity correlations in an expanding medium~\cite{Kapusta:2011gt}. Later work involved a kinetic description of hydrodynamic fluctuations in the Bjorken expansion~\cite{Akamatsu:2016llw} and the derivation of evolution equations for correlation functions in arbitrary relativistic flows~\cite{An:2019osr}. These studies indicate that fluctuations can affect transport and lead to long-time tails, meaning that special care must be taken when performing coarse graining and dealing with short-distance contributions. The corrections caused by fluctuations have a particular dynamical origin. Nonetheless, they do not, on their own, give rise to a constitutive law with an arbitrary fractional spatial exponent.

Non-Gaussian fluctuations, on the other-hand, also play an important role in the study of strongly-interacting matter. Higher cumulants are especially sensitive to the increasing correlation length in the neighborhood of the QCD critical point~\cite{Stephanov:2008qz}. The non-equilibrium evolution of these fluctuations has been studied using nonlinear stochastic diffusion and relativistic fluctuation dynamics~\cite{An:2020vri,An:2022jgc}, with more recent studies extending the confluent formalism to three-point correlations~\cite{An:2026glk}. This body of work shows that non-Gaussian field statistics do not have to come about because of non-Gaussian microscopic forcing: nonlinear evolution and multiplicative noise are capable of producing higher correlations. In the case of exact stable forcing with infinite variance, a different statistical assumption is made. A model based on such forcing must therefore define its observables via probability laws that are still valid when the ordinary cumulants do not exist.

Fractional dynamics offers a well-established way of describing transport in cases beyond ordinary diffusion~\cite{Metzler2000}. In a system that is spatially homogeneous and isotropic, replacing the Laplacian by its fractional power leads to a relaxation rate that is proportional to $|\mathbf{k}|^\alpha$, where $\alpha$ ranges from $0<\alpha\leq 2$. The associated infinite space propagator is a symmetric spatially stable kernel, ordinary Gaussian diffusion being obtained in the case when $\alpha=2$. When $\alpha< 2$, the algebraic spatial tails of this kernel make it necessary to use a characteristic scale or an appropriate fractional moment rather than the mean-square displacement. This spatial generalization is still local in time and must be distinguished from the fractional time derivatives employed to describe memory~\cite{Gavassino:2026ebx}. Moreover, the definition of the fractional Laplacian depends on the domain and on the boundary conditions~\cite{lischke2019fractionallaplacian}; specifying that the operator is, therefore, part of the physical model.

Anomalous transport is already known to occur in systems featuring conserved hydrodynamic variables. The nonlinear fluctuating hydrodynamics of anharmonic chains offers a systematic framework for examining deviations from ordinary diffusive scaling~\cite{Spohn:2014kxb}. A fractional macroscopic energy evolution has also been obtained for harmonic chains subjected to conservative stochastic perturbations~\cite{Jara2015}. These findings show that fractional relaxation can arise from the underlying many-body dynamics in certain specific cases. They do not mean that there is a universal fractional constitutive relation for a relativistic fluid. Indeed, they lead to a \textit{phenomenological question}: what happens if a specified fractional spatial response is incorporated into the conserved currents of a linear relativistic hydrodynamic model?

Heavy-ion femtoscopy provides another motivation for studying stable spatial
profiles~\cite{Lisa:2005dd,PHENIX:2024vjp,Csanad:2024hva,Csanad:2026dkj}. Cs\"org\H{o}, Hegyi, and Zajc developed Bose--Einstein correlation functions connected to emission sources which are L\'evy-stable~\cite{Csorgo:2003uv}. Later, hadronic re-scattering calculations made the connection between anomalous pion diffusion in an expanding system and broad source distributions~\cite{Csanad:2007fr,Kincses:2024lnv}. The work of Ref.~\cite{Kincses:2024lnv} connects broad freeze-out distributions to heavy-tailed step lengths along the sequences of interactions and decays that produce final-state pions. Dilution of the medium increases the mean-free-path during the evolution, while resonance decays also contribute to long steps. Such dynamics motivates investigating effective transport beyond ordinary diffusion.

From the experimental side, the PHENIX Collaboration discovered that L\'evy-stable source parametrizations are able to describe the two-pion correlations in Au$+$Au collisions at $\sqrt{s_{\rm NN}}=200$ GeV~\cite{PHENIX:2017ino}, whereas the CMS Collaboration studied the L\'evy parameters in Pb$+$Pb collisions at $\sqrt{s_{\rm NN}} = 5.02$ TeV~\cite{CMS:2023xyd}. Furthermore, NA61/SHINE experiment also reports two-pion femtoscopic correlations in Be$+$Be collisions at $\sqrt{s_{\rm NN}} = 16.84$ GeV~\cite{NA61SHINE:2023qzr}. These studies have direct phenomenological significance with regard to deviations from Gaussian source shapes. It should be noted, though, that an emission source is the result of the system's complete evolution and its transformation into particles. Therefore, the L\'evy index that is obtained from the fit cannot be identified with a hydrodynamic transport exponent or with an index representing noise amplitudes unless there is an explicit dynamical connection.

The difference between spatial propagation and amplitude statistics is at the heart of the present study. We refer to the transport exponent as $\alpha$ and to the index of the symmetric stable stochastic forcing as $a$, with $0<a\leq 2$. The first determines the way in which a disturbance spreads and the manner in which Fourier modes decay. The second determines the probability distribution of the stochastic increments. Stable laws extend the Gaussian family and possess a well developed probabilistic theory, covering stochastic integrals and linear processes~\cite{Samorodnitsky1994}. The use of them in this context is based on a phenomenological assumption. In particular, a stable noise law is not implied by the presence of a fractional spatial operator. If the initial data and the forcing are Gaussian, linear evolution keeps the field Gaussian, even when the real-space propagation kernel has Levy tails. On the other hand, stable forcing can lead to heavy-tailed amplitudes of the modes when an ordinary diffusive relaxation law is applied.

The way in which fluctuations are quantified is also determined by this separation. When $a=2$, the covariance functions and the static susceptibilities apply to the Gaussian theory, and an equilibrium matching condition establishes the relationship between noise and dissipation. If the variable is non-degenerate and symmetric stable with $a<2$, its variance becomes infinite; when $a\leq 1$, even the mean is not defined, although a symmetry center is still well defined~\cite{Samorodnitsky1994}. In such cases, characteristic functions, existing fractional moments, and codifference provide appropriate statistical descriptions. Codifference is especially useful for assessing dependence in situations where the covariance is not available~\cite{Wy_oma_ska_2015}. The phenomenon of linear relaxation caused by stable noise has been investigated in the Langevin and fractional Fokker-Planck literature~\cite{Jespersen:1999zz}. We make use of this framework in formulating the regulated hydrodynamic fluctuation problem, without regarding its stationary laws with infinite variance as thermal equilibrium distributions.

The fact that the theory is relativistic imposes further constraints on this approach. Stability and causality are independent conditions: traditional first-order dissipative formulations may show instabilities~\cite{Hiscock:1985zz,Geroch:1990bw,Geroch:1995bx}. In order to deal with these problems, transient theories such as that of Israel and Stewart~\cite{Israel:1976tn,Israel:1979wp} have been used, and subsequent research has shown that appropriate hydrodynamic frames can remove these problems to form stable first-order descriptions~\cite{Bemfica:2017wps,Kovtun:2019hdm,Armas:2020mpr,Bhambure:2024gnf,Bhattacharyya:2024tfj,Bhattacharyya:2024ohn}. Simply because a spatial fractional evolution operator is included in the relativistic conservation equations does not mean that it inherits these properties; it has a continuum kernel with instantaneous spatial tails. Finite speed L\'evy walks~\cite{Zaburdaev_2015} and stochastic processes based on relativistic velocity addition~\cite{desouza2025relativisticlevyprocesses} deal with similar transport problems using other methods. Hence, the present model is defined on prescribed spacelike hypersurfaces and is to be interpreted within a certain effective range of scales.

In the present context, we provide a framework of fractional charge and momentum transport around a homogeneous, neutral, and charge symmetric background in the Landau frame\footnote{It is also possible to perform this analysis in other frames, such as the Density Frame~\cite{Armas:2020mpr,Bhambure:2024gnf,Basar:2024qxd,Bhambure:2024axa} which we leave for the future.}; fractional powers of the positive spatial Laplacian appear in the dissipative constitutive relations, whereas the equations for charge and energy-momentum conservation retain their standard form. Both deterministic dissipation and stochastic forcing operate via fluxes, and the resulting formulation ensures that the integrated conserved quantities are preserved in each case, provided that the appropriate boundary conditions are satisfied. A finite spatial regulator, together with an explicit treatment of the uniform mode, makes the operator and noise prescriptions clear. Owing to these choices, the transport law, the stochastic amplitude law, and the spatial structure of the forcing can be varied independently within this framework.

The homogeneous analysis deals with charge diffusion, the relaxation of transverse momentum, and the coupled longitudinal sound sector. The relaxation rates of the charge and shear modes are proportional to $|\mathbf{k}|^\alpha$, while for sound, there is a competition between the ideal acoustic term and the fractional attenuation. This competition leads to three different long-wavelength regimes. When $\alpha > 1$, sound remains only weakly damped at sufficiently small wave numbers; when $\alpha=1$, it is the damping coefficients that decide whether propagation can take place; and in the case of $\alpha<1$, the formal infrared modes become overdamped. The third regime demands special attention since the fractional constitutive correction is no longer uniformly small at long wavelengths. Therefore, the exact linear mode analysis not only identifies the response predicted by the model but also specifies the limits within which the model can be interpreted as a perturbative hydrodynamic constitutive expansion.

We apply the same rules concerning conservation and regulation to obtain the stochastic evolution. In the case of the Gaussian sector, in order to match a local quadratic equilibrium measure it is necessary to have a flux covariance that is spatially structured and associated with fractional dissipative operator; alternatively, one can choose spatially white flux noise, and this generally results in a different stationary density spectrum. For stable forcing, the analysis gives rise to the characteristic functions and functionals, together with the relaxation of the stable scale parameters and observables derived from the existing fractional moments and codifference. Although the finite spatial resolution determines the random variables under consideration, it does not cut off the tails of their amplitude distributions. Thus, the exact stable formulas are statements regarding the linear stochastic model, and their application to fluid fluctuations demands that typical amplitudes stay within the range where the model is valid.

In order to study the effects of expanding background, we choose a Bjorken background~\cite{Bjorken:1982qr} for the charge sector. This geometry offers a simple situation in which dilution, longitudinal stretching, and stochastic production can be separated, and it has long been employed to investigate relativistic hydrodynamic fluctuations~\cite{Kapusta:2011gt,Akamatsu:2016llw,Basar:2026fol,daSilva:2026pwn}.
The fractional operator is inherently defined on constant proper-time spatial slices. By expressing the evolution in terms of charge per unit spacetime rapidity, one is able to separate geometric dilution from transport, and it is the redshift of the physical longitudinal wave numbers that makes the fractional relaxation explicitly time dependent. The solution keeps the initial fluctuations, as well as the noise that has been accumulated during expansion. It also draws a distinction between an instantaneous Gaussian equilibrium target and the fluctuation spectrum that the evolving system actually attains. In the case of stable forcing, the corresponding characteristic functional enables rapidity window observables to be obtained without the need to assume a finite variance.

We begin in Sec.~\ref{sec:framework-conventions} with the assumptions, conventions, and range of validity of the model. Section~\ref{sec:fractional_operator} defines the fractional spatial operators, which we then use in Sec.~\ref{sec:constitutive_relations} to construct the dissipative currents and examine conservation and dissipation. With these ingredients in place, we derive the charge, shear, and sound modes in Sec.~\ref{sec:linear_modes} and their propagation kernels and linear response functions in Sec.~\ref{sec:kernels_response}. Section~\ref{sec:stable_noise} turns to stochastic forcing, first establishing the Gaussian equilibrium limit and then treating stable noise through characteristic functions and suitable fluctuation observables. In Sec.~\ref{sec:bjorken_application}, we follow charge fluctuations on a Bjorken expanding background and investigate how expansion affects their relaxation and statistics. We summarize in Sec.~\ref{sec:concl} the main results, limitations, and directions for future work.
\section{Framework and conventions}
\label{sec:framework-conventions}
\subsection{Effective framework and domain of validity}
\label{sec:framework}
We present a linear phenomenological description of conserved-density fluctuations in a relativistic fluid with both spatially nonlocal dissipation and stable stochastic forcing. The theory is homogeneous and is defined on equal-time hypersurfaces orthogonal to a constant background four-velocity. We extend this framework to charge fluctuations on a Bjorken expanding background, which is defined separately on constant-proper-time hypersurfaces.

The deterministic transport exponent, $0<\alpha\leq2$, sets the charge and transverse-momentum relaxation rates as
\begin{equation}
  \omega_{\mathrm{diff}}(\mathbf{k})=-iD_\alpha |\mathbf{k}|^\alpha,
  \qquad
  \omega_{\mathrm{shear}}(\mathbf{k})=-i\Gamma_\alpha |\mathbf{k}|^\alpha,
  \qquad D_\alpha,\Gamma_\alpha>0,
  \label{eq:target_fractional_modes}
\end{equation}
where the dimensions of the coefficients follow $[D_\alpha]=[\Gamma_\alpha]=[\mathrm{length}]^\alpha/[\mathrm{time}]$. 
The constitutive relations reproduce ordinary linear first-order dissipative hydrodynamics when $\alpha=2$ and are spatially nonlocal when $\alpha<2$. The charge and energy-momentum conservation laws are
\begin{equation}
  \partial_\mu N^\mu=0,
  \qquad
  \partial_\mu T^{\mu\nu}=0,
  \label{eq:conservation_framework}
\end{equation}
where partial derivatives are replaced by covariant derivatives in curvilinear coordinates. Here, the dissipation and noise are introduced via fluxes so that the total conserved quantities remain constant in each case under the given periodic or vanishing-total-flux boundary conditions.

The corrections to the constitutive relations have spatial order $\alpha-1$. For a fixed perturbation amplitude, these corrections vanish as $k\to0$ only when $\alpha>1$, whereas the $\alpha=1$ case is marginal. Moreover, $\alpha<1$ does not define a uniformly small long-wavelength correction. We work in the interval $0<\alpha\leq2$ for $\alpha$ for the formal linear evolution problem and distinguish the sound regimes in Section~\ref{sec:longitudinal-sound-regime}. The continuum propagation kernel has instantaneous spatial tails and does not enforce a microscopic light cone. In particular, its characteristic length $(D_\alpha t)^{1/\alpha}$ can grow faster than $t$ when $\alpha<1$, precluding unrestricted asymptotic spreading by bounded-speed carriers. Finite-speed L\'evy walks, such as the pion L\'evy walk of Ref.~\cite{Kincses:2024lnv}, circumvent this problem via their propagator having a L\'evy-stable central part, and a cut off at $|x|\approx vt$~\cite{Zaburdaev_2015}. The fractional operator used here describes this central part. Applications therefore require a specified range of wavelengths, times, and separations.

As mentioned in the introduction, the stochastic parameter $0<a\leq2$ specifies the amplitude law of the stochastic forcing. Symmetric $a$-stable noise is Gaussian in character when $a=2$. Furthermore, a non-degenerate stable variable has divergent variance when $a<2$, and no first moment exists for the range $a\leq1$. In the latter case, however, symmetry fixes a location rather than a mean. It should be understood that the fractional deterministic propagation alone does not change Gaussian initial data and Gaussian forcing into non-Gaussian fields. Additionally, Gaussian equilibrium matching requires the flux covariance to be related to the dissipative operator and thermodynamic susceptibilities. For the situation $a<2$, the noise strengths and spatial structure are phenomenological inputs, without assuming an equilibrium fluctuation-dissipation relation.

Stochastic observables are defined at finite spatial resolution. Their existence and moment conditions are distinguishable: $0<p<a$ gives finite fractional moments of an existing stable variable but does not establish the existence of an unsmeared continuum field. Spatial regularization also leaves the unbounded amplitude support intact. The exact stable tails derived below are properties of the linear stochastic model.
\subsection{Notations and thermodynamics}
\label{sec:conventions}
We adopt natural units where $c=\hbar=k_B=1$ and work with `mostly plus' metric signature $(-,+,+,+)$. Greek indices are spacetime indices, and Latin indices denote spatial components in the homogeneous rest frame. The fluid four-velocity satisfies the normalization
\begin{equation}
 u_\mu u^\mu=-1.
 \label{eq:velocity_normalization}
\end{equation}
The transverse projector is defined as
\begin{equation}
 \Delta^{\mu\nu}=g^{\mu\nu}+u^\mu u^\nu,
 \qquad
 \Delta^\mu{}_{\rho}\Delta^\rho{}_{\nu}=\Delta^\mu{}_{\nu},
 \qquad
 \Delta^{\mu\nu}u_\nu=0.
 \label{eq:spatial_projector}
\end{equation}
Writing the spacetime covariant derivative as $\mathcal{D}_\mu$, we define
\begin{equation}
 D=u^\mu\mathcal D_\mu,
 \qquad
 \nabla^\mu=\Delta^{\mu\nu}\mathcal D_\nu,
 \qquad
 \theta=\mathcal D_\mu u^\mu,
 \label{eq:derivative_conventions}
\end{equation}
and
\begin{equation}
 \Delta^{\mu\nu\alpha\beta} =\frac12\left(\Delta^{\mu\alpha}\Delta^{\nu\beta}+\Delta^{\mu\beta}\Delta^{\nu\alpha}\right)
  -\frac13\Delta^{\mu\nu}\Delta^{\alpha\beta}.
 \label{eq:shear_projector}
\end{equation}
Our shear-tensor definition is
\begin{equation}
 \sigma^{\mu\nu}
 =\Delta^{\mu\nu\alpha\beta}\mathcal D_\alpha u_\beta
 =\frac12\left(\nabla^\mu u^\nu+\nabla^\nu u^\mu\right)
  -\frac13\Delta^{\mu\nu}\theta,
 \label{eq:shear_definition}
\end{equation}
which satisfies $u_\mu\sigma^{\mu\nu}=0$, $g_{\mu\nu}\sigma^{\mu\nu}=0$.
For a fluid with one conserved charge, the local equilibrium equation of state is $P=P(\epsilon,n)$, or equivalently $P=P(T,\mu)$. Extensive thermodynamics, then, satisfies
\begin{equation}
 d\epsilon=T\,ds+\mu\,dn,
 \qquad dP=s\,dT+n\,d\mu,
 \qquad w\equiv\epsilon+P=Ts+\mu n\,,
 \label{eq:thermodynamic_relations}
\end{equation}
where $\epsilon$, $P$, $s$, $n$, $T$, $\mu$, and $w$ are the energy density, pressure, entropy density, number density, temperature, chemical potential, and enthalpy density, respectively.
The homogeneous reference state, denoted by a subscript $0$, has the static fluid velocity
\begin{equation}
 u_0^\mu=(1,0,0,0),
 \qquad
 u^\mu=u_0^\mu+\delta u^\mu,
 \qquad
 u_{0\mu}\delta u^\mu=0,
 \label{eq:background_velocity}
\end{equation}
where $\delta u^0=0$ at the linear order. 
We expand the energy density and number density as $\epsilon=\epsilon_0+\delta\epsilon$ and $n=n_0+\delta n$.

To separate charge diffusion channel from the sound channel, we assume $\mu_0=n_0=0$ and impose charge-conjugation symmetry
\begin{equation}
 P(T,\mu)=P(T,-\mu),
 \label{eq:charge_symmetry}
\end{equation}
which results in $\epsilon$ being even and $n$ being odd in $\mu$. Then we define the specific heat capacity and susceptibility as
\begin{equation}
 c_V\equiv\left.\left(\frac{\partial\epsilon}{\partial T}\right)_\mu\right|_0>0,
 \qquad
 \chi\equiv\left.\left(\frac{\partial n}{\partial(\mu/T)}\right)_T\right|_0
 =T_0\left.\left(\frac{\partial n}{\partial\mu}\right)_T\right|_0>0.
 \label{eq:equilibrium_susceptibilities}
\end{equation}
The linear thermodynamic variations are
\begin{equation}
 \delta\epsilon=c_V\delta T,
 \qquad
 \delta n=\chi\,\delta\!\left(\frac{\mu}{T}\right)
         =\frac{\chi}{T_0}\delta\mu,
 \qquad
 \delta P=s_0\delta T=c_s^2\delta\epsilon,
 \label{eq:neutral_thermodynamic_variations}
\end{equation}
where the speed of sound squared is
\begin{equation}
 c_s^2\equiv
 \left.\frac{dP(T,0)/dT}{d\epsilon(T,0)/dT}\right|_{T_0}
 =\frac{s_0}{c_V},
 \qquad w_0=T_0s_0.
 \label{eq:neutral_sound_speed}
\end{equation}
We assume that $T_0,w_0>0$ and the speed of sound squared satisfies $0<c_s^2\leq1$. Note that the upper bound concerns the ideal equation of state. Under these assumptions, a pure charge perturbation has $\delta\epsilon=\delta T=\delta P=0$, and a vanishing background charge density, $n_0=0$, removes the linear convective charge-velocity coupling. Away from this neutral symmetric state, the coupled thermodynamic system must be retained.

For further calculations, we follow the Fourier convention as
\begin{equation}
 \delta X(t,\mathbf x)
 =\int\frac{d\omega}{2\pi}\frac{d^3k}{(2\pi)^3}
 e^{-i\omega t+i\mathbf k\cdot\mathbf x}
 \delta X(\omega,\mathbf k).
 \label{eq:fourier_convention}
\end{equation}
Thus $\partial_t\mapsto-i\omega$, $\partial_i\mapsto ik_i$, and damping corresponds to $\operatorname{Im}\omega<0$. We denote the magnitude of the wave-vector as $k=|\bk|$.
\section{Fractional spatial operator on given backgrounds}
\label{sec:fractional_operator}
In the homogeneous background we define the non-negative spatial operator as
\begin{equation}
 A\equiv-\Delta_0^{\mu\nu}\partial_\mu\partial_\nu
 =-\delta^{ij}\partial_i\partial_j.
 \label{eq:positive_spatial_operator}
\end{equation}
We work on $\R^3$ or in a cubic periodic box of length $L$. The domain and boundary prescription are part of the operator definition. Note that a non-periodic bounded domain requires a separate choice~\cite{lischke2019fractionallaplacian}.
On $\mathbb R^3$, the fractional power is the Fourier multiplier, which is
\begin{equation}
 \widetilde{A^{\alpha/2}f}(\mathbf k)
 =|\mathbf k|^\alpha\widetilde f(\mathbf k),
 \qquad {\rm where} \qquad 0<\alpha\leq2.
 \label{eq:fractional_fourier_multiplier}
\end{equation}
Its self-adjoint $L^2(\mathbb R^3)$ domain is written as $H^\alpha(\mathbb R^3)$.
Smooth, rapidly decreasing functions are all that are needed to introduce the deterministic identities below. 
In the periodic box, the Fourier normalization is
\begin{equation}
 f(\mathbf x)=\frac1V\sum_{\mathbf n\in\mathbb Z^3}
 f_{\mathbf n}e^{i\mathbf k_{\mathbf n}\cdot\mathbf x},
 \qquad
 f_{\mathbf n}=\int_V d^3x\,e^{-i\mathbf k_{\mathbf n}\cdot\mathbf x}f(\mathbf x),
 \qquad
 \mathbf k_{\mathbf n}=\frac{2\pi}{L}\mathbf n,
 \qquad V=L^3.
 \label{eq:periodic_fourier_convention}
\end{equation}
Interestingly, the multiplier $|\mathbf k_{\mathbf n}|^\alpha$ annihilates the constant mode. For a conserved density, that mode is kept as a constant of motion.

The constitutive relations require an additional operator defined as
\begin{equation}
 \mathcal R_\alpha\equiv A^{(\alpha-2)/2},
 \qquad
 (\mathcal R_\alpha f)_{\mathbf n}
 =|\mathbf k_{\mathbf n}|^{\alpha-2}f_{\mathbf n},
 \qquad \mathbf n\neq\mathbf0.
 \label{eq:inverse_fractional_operator}
\end{equation}
When $\alpha<2$, this negative power is defined on the zero-mean subspace in the periodic box. On $\mathbb R^3$, its domain is consists of functions $f\in L^2$ for which $|\mathbf k|^{\alpha-2}\widetilde f \in L^2$.  But when $\alpha=2$, it is the identity. Since derivatives of smooth periodic fields have zero mean, the composite flux operator is defined by
\begin{equation}
 (\mathcal R_\alpha\partial_i f)_{\mathbf n}
 =
 \begin{cases}
 i k_{\mathbf n,i}|\mathbf k_{\mathbf n}|^{\alpha-2}f_{\mathbf n},
 &\mathbf n\neq\mathbf0,\\
 0,&\mathbf n=\mathbf0.
 \end{cases}
 \label{eq:composite_flux_operator}
\end{equation}
The same multiplier, mentioned above, defines the infinite-space operator. In three dimensions, $\mathcal R_\alpha\partial_i f \in L^2$ for every $\alpha>0$ when $f$ is smooth and rapidly decreasing. We find that the commutation of the constant-coefficient Fourier multipliers reads
\begin{equation}
 \sum_i\partial_i\mathcal R_\alpha\partial_i f
 =-A^{\alpha/2}f.
 \label{eq:fractional_flux_divergence}
\end{equation}
Although its flux multiplier scales as $k^{\alpha-1}$, the divergence vanishes as $k^\alpha$ for all values of $\alpha>0$. The well-defined density evolution, therefore, need not correspond to a small long-wavelength constitutive current.

For sufficiently regular functions, $f$, the spectral construction also gives the integrated positivity identity
\begin{equation}
 \sum_i\langle\partial_i f,\mathcal R_\alpha\partial_i f\rangle
 =\langle f,A^{\alpha/2}f\rangle
 =\|A^{\alpha/4}f\|_2^2\geq0,
 \label{eq:fractional_positivity}
\end{equation}
where $\langle f,g\rangle=\int d^3x\,f^*g$ on the chosen domain. Note that this is an integrated positivity statement.

For vectors and tensors, $\mathcal R_\alpha$ acts component-wise in a determined Cartesian basis. It commutes with the constant background projectors and preserves transversality and tracelessness on its domain. Neither this property nor Eq.~\eqref{eq:fractional_flux_divergence} allows derivatives to be commuted through spatially varying coefficients or projectors.

For the Bjorken expanding background, Milne coordinates $(\tau,x,y,\eta)$ give the length
$d s^2=-d\tau^2+d x^2+d y^2+\tau^2 d \eta^2$ where $\tau$ and $\eta$ is the proper-time and spacetime rapidity, respectively.
On each constant-$\tau$ slice, the induced metric is then $h_{ab}=\operatorname{diag}(1,1,\tau^2)$, and the intrinsic scalar operator is defined as
\begin{equation}
 A_\tau\equiv
 -\frac1{\sqrt h}\partial_a\!\left(\sqrt h\,h^{ab}\partial_b\right)
 =-\partial_x^2-\partial_y^2-\frac{1}{\tau^{2}}\partial_\eta^2,
 \qquad \sqrt h=\tau.
 \label{eq:bjorken_intrinsic_operator}
\end{equation}
Its fractional powers are defined spectrally at fixed proper-time $\tau$. In the rapidity-dependent sector, the intrinsic scalar operator is written as
\begin{equation}
 A_\tau^{\alpha/2}e^{ik_\eta\eta}
 =\frac{|k_\eta|^\alpha}{\tau^\alpha}e^{ik_\eta\eta},
 \label{eq:bjorken_fractional_symbol}
\end{equation}
where $k_\eta$ is dimensionless and $|k_\eta|/\tau$ is the physical wave number. This time-dependent intrinsic operator differs from the projected spacetime Hessian. For a comoving flow $u_0^\mu=(1,0,0,0)$ and a scalar $f$, it is
\begin{equation}
 \Delta_0^{\mu\nu}\mathcal D_\mu\mathcal D_\nu f
 =-A_\tau f-\frac1\tau\partial_\tau f.
 \label{eq:intrinsic_projected_distinction}
\end{equation}
We didn't assume any commutation relation with $\partial_\tau$. Moreover, the homogeneous expansion scalar $\theta_0=1/\tau$ lies outside the zero-mean domain of $A_\tau^{(\alpha-2)/2}$ when $\alpha<2$. We, therefore, apply this operator to charge perturbations on a given background, rather than using it to construct the background viscous stress.
\section{Conservation laws and linear Landau frame constitutive relations}
\label{sec:constitutive_relations}
The Landau frame definition of the charge current and symmetric energy-momentum tensor is
\beq
 N^\mu &=& nu^\mu+\nu^\mu, \nonumber\\
 T^{\mu\nu} &=&\epsilon u^\mu u^\nu+(P+\Pi)\Delta^{\mu\nu}+\pi^{\mu\nu}\,,
 \label{eq:landau_decomposition}
\eeq
where $\nu^\mu$ is the charge-diffusion current, $\Pi$ is the bulk viscous pressure, and $\pi^{\mu\nu}$ is the symmetric shear-stress tensor. They satisfy the constraints
\begin{equation}
u_\mu\nu^\mu=0,
 \qquad u_\mu\pi^{\mu\nu}=0,
 \qquad g_{\mu\nu}\pi^{\mu\nu}=0,
 \qquad u_\mu T^{\mu\nu}=-\epsilon u^\nu.
 \label{eq:landau_constraints}
\end{equation}
The dissipative quantities vanish in the homogeneous reference state, hence, their linear constraints involve $u_0^\mu$.

We introduce the following definitions for the ease of further calculations
\begin{equation}
 r\equiv\delta\!\left(\frac{\mu}{T}\right)=\frac{\delta n}{\chi},
 \qquad
 \delta\theta=\partial_\mu\delta u^\mu,
 \qquad
 \delta\sigma^{\mu\nu}
 =\Delta_0^{\mu\nu\alpha\beta}\partial_\alpha\delta u_\beta,
 \qquad \nabla_0^\mu=\Delta_0^{\mu\nu}\partial_\nu.
 \label{eq:linear_thermodynamic_forces}
\end{equation}
Using $\mathcal R_\alpha$ from Section~\ref{sec:fractional_operator}, we write\footnote{The transport coefficients may also have different exponents $(\kappa_{\alpha_{n}}, \zeta_{\alpha_{\zeta}}, \eta_{\alpha_{\eta}})$. We use a common exponent for the sake of simplicity. The formulation, established here, can be generalized straightforwardly to have different exponents for the different transport coefficients by using a separate fractional operator in each constitutive relation. We plan to pursue this in the future.}
\begin{equation}
 \nu^\mu=-\kappa_\alpha\mathcal R_\alpha\nabla_0^\mu r,
 \qquad
 \Pi=-\zeta_\alpha\mathcal R_\alpha\delta\theta,
 \qquad
 \pi^{\mu\nu}=-2\eta_\alpha\mathcal R_\alpha\delta\sigma^{\mu\nu}.
 \label{eq:linear_fractional_closure}
\end{equation}
The transport coefficients satisfy $\kappa_\alpha,\eta_\alpha,\zeta_\alpha\geq0$, with the dimensions
$[\kappa_\alpha]=[\mathrm{length}]^{\alpha-4}$ and
$[\eta_\alpha]=[\zeta_\alpha]=[\mathrm{length}]^{\alpha-5}$.
We assume they have a common exponent in the current work. The gradient fields have zero spatial mean in the periodic problem, and the background constraints follow from the commutation properties in Section~\ref{sec:fractional_operator}. When $\alpha=2$, $\mathcal R_\alpha =1$, and Eq.~\eqref{eq:linear_fractional_closure} reproduce the ordinary linear first-order Landau-frame relations.

For the neutral background $n_0=0$, the complete current and stress perturbations at this order are written as
\begin{equation}
 \begin{aligned}
 \delta N^\mu&=\delta n\,u_0^\mu+\nu^\mu,\\
 \delta T^{\mu\nu}
 &=\delta\epsilon\,u_0^\mu u_0^\nu
 +w_0\left(u_0^\mu\delta u^\nu+\delta u^\mu u_0^\nu\right)
 +(c_s^2\delta\epsilon+\Pi)\Delta_0^{\mu\nu}
 +\pi^{\mu\nu}.
 \end{aligned}
 \label{eq:linear_current_stress}
\end{equation}
We discarded the terms that are quadratic in the perturbations. Then the charge and energy-momentum conservation give, in the background rest frame,
\begin{equation}
 \begin{aligned}
 \partial_t\delta n+\partial_i\nu^i&=0,\\
 \partial_t\delta\epsilon+w_0\partial_i\delta u^i&=0,\\
 w_0\partial_t\delta u^i
 +c_s^2\partial_i\delta\epsilon
 +\partial_i\Pi+\partial_j\pi^{ji}&=0.
 \end{aligned}
 \label{eq:linear_conservation_equations}
\end{equation}
The fractional power in Eq.~\eqref{eq:linear_fractional_closure} is chosen such that the divergence of each dissipative flux has a spatial order $\alpha$. For instance, at a non-zero wave number,
\begin{equation}
 \nu^i(\omega,\mathbf k)
 =-i\kappa_\alpha k_i|\mathbf k|^{\alpha-2} \, r(\omega,\mathbf k),
 \qquad
 ik_i\nu^i=\kappa_\alpha|\mathbf k|^\alpha \, r.
 \label{eq:charge_flux_symbol}
\end{equation}
The positive divergence term produces charge relaxation, and the viscous tensor contractions fix the corresponding momentum coefficients. We would like to emphasize an important point here. The effective coefficients diverge when $\alpha<2$, however, these coefficients parametrize fractional transport and are not identified with finite ordinary vanishing wave-number transport coefficients.

For real and sufficiently regular perturbations, consider the following positive, dimensionless functional
\begin{equation}
 \mathcal H_2
 =\frac12\int d^3x\left[
 \frac{(\delta\epsilon)^2}{T_0^2c_V}
 +\frac{(\delta n)^2}{\chi}
 +\frac{w_0}{T_0}\delta u^i\delta u_i
 \right].
 \label{eq:quadratic_functional}
\end{equation}
Using Eq.~\eqref{eq:linear_conservation_equations} and integrating by parts yields
\begin{equation}
 \frac{d\mathcal H_2}{dt}
 =\int d^3x\left[
 \nu^i\partial_i r
 +\frac{\Pi}{T_0}\delta\theta
 +\frac1{T_0}\pi^{ij}\delta\sigma_{ij}
 \right].
 \label{eq:quadratic_balance}
\end{equation}
The ideal pressure and energy terms cancel because $w_0/(T_0^2c_V)=c_s^2/T_0$. The viscous contraction uses the symmetry and tracelessness properties of $\pi^{ij}$. Substitution of the constitutive relations then yields
\begin{equation}
 \begin{aligned}
 \frac{d\mathcal H_2}{dt}
 ={}&-\kappa_\alpha\sum_i
 \langle\partial_i r,\mathcal R_\alpha\partial_i r\rangle
 -\frac{\zeta_\alpha}{T_0}
 \langle\delta\theta,\mathcal R_\alpha\delta\theta\rangle
 -\frac{2\eta_\alpha}{T_0}\sum_{i,j}
 \langle\delta\sigma_{ij},\mathcal R_\alpha\delta\sigma_{ij}\rangle
 \leq0.
 \end{aligned}
 \label{eq:integrated_dissipation}
\end{equation}
Every quadratic form on the RHS is non-negative by the spectral definition of $\mathcal R_\alpha$. Thus, $\mathcal H_2$ is non-increasing for the deterministic rest-frame evolution, while the uniform conserved perturbations remain undamped. 
\section{Linear modes around homogeneous equilibrium}
\label{sec:linear_modes}
We analyze the deterministic equations of Section~\ref{sec:constitutive_relations} concerning the neutral, charge-conjugation-symmetric equilibrium specified in Section~\ref{sec:conventions}. All thermodynamic derivatives and transport coefficients are evaluated at that state. For a non-zero wave vector, rotational invariance permits us to choose $\mathbf k=k\hat{\mathbf x}$ with $k>0$. Perturbations, $e^{-i\omega t+ikx}$, are spacetime dependent. The five independent hydrodynamic perturbations are one charge mode, two transverse-momentum modes, and two longitudinal energy-momentum modes.
\subsection{Charge diffusion}
Charge-conjugation symmetry and $n_0=0$ allow the charge equation to be independent of the energy and velocity perturbations at the linear order. Using $r=\delta n/\chi$ and Eq.~\eqref{eq:charge_flux_symbol}, charge conservation reads
\begin{equation}
 \left(-i\omega+D_\alpha k^\alpha\right)\delta n=0,
 \qquad D_\alpha\equiv\frac{\kappa_\alpha}{\chi},
 \qquad \omega_{\mathrm{diff}}(k)=-iD_\alpha k^\alpha.
 \label{eq:charge_mode}
\end{equation}
This decoupled mode becomes damped for $\kappa_\alpha>0$ and reduces to ordinary diffusion when $\alpha=2$.
\subsection{Transverse momentum}
For a transverse polarization $\delta u^y$ (in $y$-direction), the expansion perturbation vanishes, thus, $\delta \theta =0$. Then the non-vanishing shear components are
\begin{equation}
 \delta\sigma^{xy}=\frac{ik}{2}\delta u^y,
 \qquad
 \pi^{xy}=-i\eta_\alpha k^{\alpha-1}\delta u^y.
 \label{eq:transverse_stress}
\end{equation}
Note that the factor of two in the constitutive relation cancels the factor of one-half in the shear tensor. Momentum conservation, therefore, becomes
\begin{equation}
 \left(-i\omega+\Gamma_\alpha k^\alpha\right)\delta u^y=0,
 \qquad \Gamma_\alpha\equiv\frac{\eta_\alpha}{w_0},
 \qquad \omega_{\mathrm{shear}}(k)=-i\Gamma_\alpha k^\alpha.
 \label{eq:shear_mode}
\end{equation}
The polarization in the $z$-direction also has the same dispersion relation. The two shear modes become damped when $\eta_\alpha>0$, and the bulk viscosity does not appear. Since $w_0$ is constant, the corresponding transverse momentum density $g_T=w_0\delta u^y$ follows the same relaxation law. Each charge or shear Fourier amplitude evolves as $X(t,\mathbf{k})=e^{-\lambda_k(t-t_0)}X(t_0,\mathbf{k})$, with $\lambda_k=D_\alpha k^\alpha$ or $\Gamma_\alpha k^\alpha$, respectively.
\subsection{Longitudinal energy and momentum}
\label{sec:longitudinal-sound-regime}
The longitudinal variables are the perturbations in $\delta\epsilon$ and $\delta u^x$, with $\delta P=c_s^2\delta\epsilon$. Their viscous contributions are the following
\begin{equation}
 \delta\theta=ik \, \delta u^x,
 \qquad
 \delta\sigma^{xx}=\frac23 \, ik \,\delta u^x,
 \qquad
 \Pi+\pi^{xx}
 =-i\left(\zeta_\alpha+\frac43\eta_\alpha\right)k^{\alpha-1}\delta u^x.
 \label{eq:longitudinal_stress}
\end{equation}
The conservation equations then take the form
\begin{equation}
 \begin{pmatrix}
 -i\omega & ikw_0\\
 ikc_s^2/w_0 & -i\omega+\Gamma_{s,\alpha}k^\alpha
 \end{pmatrix}
 \begin{pmatrix}\delta\epsilon\\\delta u^x\end{pmatrix}=0,
 \qquad {\rm where} \qquad
 \Gamma_{s,\alpha}\equiv
 \frac{\zeta_\alpha+\frac43\eta_\alpha}{w_0},
 \label{eq:longitudinal_matrix}
\end{equation}
and its determinant gives
\begin{equation}
 \omega^2+i\Gamma_{s,\alpha}k^\alpha\omega-c_s^2k^2=0.
 \label{eq:sound_polynomial}
\end{equation}
The two roots
\begin{equation}
 \omega_\pm(k)
 =-\frac{i\Gamma_{s,\alpha}}2k^\alpha
 \pm\sqrt{c_s^2k^2-\frac{\Gamma_{s,\alpha}^2}{4}k^{2\alpha}},
 \label{eq:exact_sound_roots}
\end{equation}
are exact. With positive speed of sound squared $c_s^2>0$ and $\Gamma_{s,\alpha}\geq0$, neither root grows exponentially. However, when the square root is real, both roots have a non-positive imaginary part. When it is imaginary, its amplitude is smaller than $\Gamma_{s,\alpha}k^\alpha/2$ for $k>0$ and $\Gamma_{s,\alpha}>0$, so both modes still decay. This agrees with the integrated dissipation inequality in Section~\ref{sec:constitutive_relations}. When $\Gamma_{s,\alpha}=0$, the roots reduce to $\omega_\pm=\pm c_sk$ for every value of $\alpha$.

For $\Gamma_{s,\alpha}>0$, we define the dimensionless ratio
\begin{equation}
 b(k)\equiv\frac{\Gamma_{s,\alpha}}{2c_s}k^{\alpha-1}.
 \label{eq:sound_damping_ratio}
\end{equation}
The modes, then, are under-damped for $b<1$, critically damped for $b=1$, and overdamped for $b>1$. The weak-damping expansion requires the stronger condition which is $b$ being much smaller than unity, $b\ll1$.
For the range $1<\alpha\leq2$, $b(k)\to0$ as $k\to0$, and, therefore,
\begin{equation}
 \omega_\pm(k)
 =\pm c_sk-\frac{i\Gamma_{s,\alpha}}2k^\alpha
 \mp\frac{\Gamma_{s,\alpha}^2}{8c_s}k^{2\alpha-1}
 +O\!\left(k^{4\alpha-3}\right).
 \label{eq:weak_sound_expansion}
\end{equation}
The leading damping rate thus becomes $\Gamma_{s,\alpha}k^\alpha/2$. The displayed sub-leading dispersive term follows from expanding the exact roots of this model.
In particular, at $\alpha=2$, the leading attenuation is the usual first-order result, whereas a complete hydrodynamic prediction at order $k^3$ would need the relevant higher-order transport terms.

When $\alpha=1$, the ratio $b$ is independent of the wave-number, and the possible roots are
\begin{equation}
 \omega_\pm(k)
 =k\left[-\frac{i\Gamma_{s,1}}2
 \pm\sqrt{c_s^2-\frac{\Gamma_{s,1}^2}{4}}\right].
 \label{eq:marginal_sound_roots}
\end{equation}
These modes are oscillatory when $\Gamma_{s,1}<2c_s$, although their damping does not become parametrically small relative to their frequency simply by taking $k\to0$. Equality gives critical damping; $\Gamma_{s,1}>2c_s$ gives two purely decaying modes. At critical damping and $k>0$, the longitudinal matrix has a repeated eigenvalue with only one independent eigenvector, so the time-domain solution can contain a factor proportional to $t$ multiplying the decaying exponential.

For $0<\alpha<1$ and fixed $\Gamma_{s,\alpha}>0$, $b(k)\to\infty$ as $k\to0$. Expanding the overdamped roots yields
\begin{equation}
 \begin{aligned}
 \omega_{\mathrm{slow}}(k)
 &=-i\frac{c_s^2}{\Gamma_{s,\alpha}}k^{2-\alpha}
   +O\!\left(k^{4-3\alpha}\right),\\
 \omega_{\mathrm{fast}}(k)
 &=-i\Gamma_{s,\alpha}k^\alpha
   +i\frac{c_s^2}{\Gamma_{s,\alpha}}k^{2-\alpha}
   +O\!\left(k^{4-3\alpha}\right).
 \end{aligned}
 \label{eq:overdamped_sound_expansion}
\end{equation}
Both the modes are gapless. The subscript ``fast'' denotes relaxation relative to the other longitudinal mode. It does not identify a gapped non-hydrodynamic excitation. The slow mode, however, has exponent $2-\alpha$, rather than $\alpha$. These are formal long-wavelength results of the linear fractional equations.

For the case $\alpha\neq1$, the formal crossover wave-number is
\begin{equation}
 k_*=\left(\frac{2c_s}{\Gamma_{s,\alpha}}\right)^{1/(\alpha-1)}.
 \label{eq:sound_crossover}
\end{equation}
For $\alpha>1$, the under-damped range is $k<k_*$. When $\alpha<1$, it is $k>k_*$. This crossover has physical relevance only if it lies within the wavelength range where the constitutive model is applicable. And, for $k=0$, all five conserved-density modes have zero frequency.
\section{Evolution kernels and linear response}
\label{sec:kernels_response}
\subsection{Retarded evolution Green functions}
We first consider the deterministic charge equation on the homogeneous background. With $A$ already defined in Section~\ref{sec:fractional_operator}, its evolution operator is
\begin{equation}
 \partial_t\delta n+D_\alpha A^{\alpha/2}\delta n=0,
 \qquad
 \widetilde K_\alpha(t,\mathbf k)=e^{-D_\alpha |\mathbf k|^\alpha t},
 \qquad t\geq0.
 \label{eq:diffusion_evolution_operator}
\end{equation}
Here, $K_\alpha$ denotes the initial-value propagation kernel. We take $D_\alpha>0$ and, for the analogous shear formulas, $\Gamma_\alpha>0$; vanishing damping gives the corresponding time-independent Fourier amplitudes. The retarded inverse of $\partial_t+D_\alpha A^{\alpha/2}$ is $G_R^{\mathrm{diff}}(t,\mathbf k)=\Theta(t)\widetilde K_\alpha(t,\mathbf k)$. It obeys $(\partial_t+D_\alpha |\mathbf k|^\alpha)G_R^{\mathrm{diff}}(t,\mathbf k)=\delta(t)$ and vanishes for $t<0$. In the Fourier convention of Section~\ref{sec:conventions}, we write
\begin{equation}
 \begin{aligned}
 G_R^{\mathrm{diff}}(t,\mathbf k)
 &=\Theta(t)e^{-D_\alpha |\mathbf k|^\alpha t},
 &G_R^{\mathrm{diff}}(\omega,\mathbf k)
 &=\frac1{D_\alpha |\mathbf k|^\alpha-i(\omega+i0^+)},\\
 G_R^{\mathrm{shear}}(t,\mathbf k)
 &=\Theta(t)e^{-\Gamma_\alpha |\mathbf k|^\alpha t},
 &G_R^{\mathrm{shear}}(\omega,\mathbf k)
 &=\frac1{\Gamma_\alpha |\mathbf k|^\alpha-i(\omega+i0^+)}.
 \end{aligned}
 \label{eq:retarded_evolution_functions}
\end{equation}
For a transverse vector source, the shear Green tensor also contains
$P_T^{ij}(\bk)=\delta^{ij}-k^ik^j/k^2$ at non-vanishing $k$, $k\ne0$.
These Green functions invert the evolution equations. A response to a density-conjugate source requires a specified coupling, as in Section~\ref{sec:repsonse-thermodynamic charge source}.
\subsection{Spatial propagation kernels}
On $\mathbb R^3$, the charge kernel and its action on initial data are as follows
\begin{equation}
 \begin{aligned}
 K_\alpha(t,\mathbf x)
 &=\int\frac{d^3k}{(2\pi)^3}
 \, e^{i\mathbf k\cdot\mathbf x-D_\alpha|\mathbf k|^\alpha t},\\
 \delta n(t,\mathbf x)
 &=\int d^3y\,K_\alpha(t-t_0,\mathbf x-\mathbf y)
 \delta n(t_0,\mathbf y),\qquad t>t_0.
 \end{aligned}
 \label{eq:spatial_kernel_solution}
\end{equation}
For $0<\alpha\leq2$ and $t>0$, $K_\alpha$ is non-negative and normalized to unit spatial integral. It approaches $\delta^{(3)}(\mathbf x)$ as $t\downarrow0$ in the distributional sense. Its convolution semi-group property follows from the multiplication of the Fourier factors, and its normalization expresses the conservation of the integrated density perturbation.

When $\alpha=2$, the Gaussian limit of the kernel becomes
\begin{equation}
 K_2(t,\mathbf x)
 =\frac1{(4\pi D_2t)^{3/2}}
 \exp\!\left[-\frac{|\mathbf x|^2}{4D_2t}\right].
 \label{eq:gaussian_heat_kernel}
\end{equation}
For $0<\alpha<2$, the kernel is an isotropic three-dimensional symmetric stable density and its scaling form looks like
\begin{equation}
 K_\alpha(t,\mathbf x)
 =(D_\alpha t)^{-3/\alpha}
 L_\alpha\!\left(\frac{\mathbf x}{(D_\alpha t)^{1/\alpha}}\right),
 \qquad
 L_\alpha(\mathbf z)
 =\int\frac{d^3q}{(2\pi)^3}e^{i\mathbf q\cdot\mathbf z-|\mathbf q|^\alpha}.
 \label{eq:stable_kernel_scaling}
\end{equation}
Note, its spatial index $\alpha$ is different from the amplitude index $a$ of the stochastic forcing.
For fixed time $t>0$ and $0<\alpha<2$, the large-distance asymptotic is
\begin{equation}
 K_\alpha(t,\mathbf x)
 \sim C_{3,\alpha}\frac{D_\alpha t}{|\mathbf x|^{3+\alpha}},
 \qquad {\rm where} \qquad
 C_{3,\alpha}
 =\frac{2^\alpha\Gamma((3+\alpha)/2)}
 {\pi^{3/2}|\Gamma(-\alpha/2)|},
 \qquad |\mathbf x|\to\infty.
 \label{eq:stable_kernel_tail}
\end{equation}
The coefficient follows from the inverse Fourier transform of the nonanalytic term $-D_\alpha t|\mathbf k|^\alpha$ away from the origin, $\mathbf x=0$, with the fractional-Laplacian normalization of Ref.~\cite{lischke2019fractionallaplacian}. This algebraic asymptotic is not the $\alpha=2$ heat-kernel formula. As a check, we explicitly wrote the integral at $\alpha=1$, which is
\begin{equation}
 K_1(t,\mathbf x)
 =\frac{D_1t}{\pi^2\left[|\mathbf x|^2+(D_1t)^2\right]^2},
 \label{eq:cauchy_heat_kernel}
\end{equation}
which has a unit integral and reproduces $C_{3,1}=1/\pi^2$. The scalar shear propagation kernel is obtained by replacing $D_\alpha$ with $\Gamma_\alpha$. 

In the periodic box, the corresponding kernel is
\begin{equation}
 K_{\alpha,L}(t,\mathbf x)
 =\frac1V \sum_{\mathbf n\in\mathbb Z^3}
 e^{i\mathbf k_{\mathbf n}\cdot\mathbf x-D_\alpha|\mathbf k_{\mathbf n}|^\alpha t},
 \qquad
 \lim_{t\to\infty}K_{\alpha,L}(t,\mathbf x)=\frac1V.
 \label{eq:periodic_heat_kernel}
\end{equation}
It is normalized over one periodic cell and preserves the spatial average and the infinite-space tail in Eq.~\eqref{eq:stable_kernel_tail} is not a large-distance asymptotic on a fixed periodic box.

These are exact kernels of the given continuum operator. A point-like initial condition formally excites arbitrarily large wave numbers. Moreover, the tail of the kernel need not be the leading tail of every evolved disturbance. For signed localized initial data with zero spatial integral, the leading kernel contribution may cancel. An equal-time correlation function also depends on the initial statistics and subsequent stochastic forcing, and is not fixed by the propagation kernel alone.
\subsection{Response to a thermodynamic charge source}
\label{sec:repsonse-thermodynamic charge source}
To define a density response, we introduce a dimensionless source $h$  which is a conjugate to $\delta n$, with the convention that the quadratic thermodynamic functional is modified by $-\int d^3x\,h\delta n$. At fixed $T_0$, $h$ corresponds to an externally imposed chemical potential perturbation divided by $T_0$. We then extend the same dissipative mobility to the thermodynamic force $r-h$, which gives
\begin{equation}
 \nu^i=-\kappa_\alpha\mathcal R_\alpha\partial_i(r-h),
 \qquad
 \partial_t\delta n+D_\alpha A^{\alpha/2}\delta n
 =\kappa_\alpha A^{\alpha/2} h.
 \label{eq:charge_source_coupling}
\end{equation}
We define the retarded response coefficient as $\delta n(\omega,\mathbf k)=\mathcal X_{nh}(\omega,\mathbf k)h(\omega,\mathbf k)$ for the vanishing initially perturbation. Then, we have
\begin{equation}
 \mathcal X_{nh}(\omega,\mathbf k)
 =\frac{\kappa_\alpha|\mathbf k|^\alpha}
 {D_\alpha|\mathbf k|^\alpha-i(\omega+i0^+)}
 =\chi\,\frac{D_\alpha|\mathbf k|^\alpha}
 {D_\alpha|\mathbf k|^\alpha-i(\omega+i0^+)}.
 \label{eq:charge_density_response}
\end{equation}
At non-zero wave number, the static response is $\mathcal X_{nh}(0,\mathbf k)=\chi$. A spatially uniform time-dependent source does not change the conserved total charge in the closed system. Accordingly, the limits $\omega\to0$ and $|\mathbf k|\to0$ do not commute. The static long-wavelength limit is $\chi$, whereas the spatially uniform response at non-zero frequency vanishes. Moreover, the response to the dimensionful chemical potential source is $\mathcal X_{nh}/T_0$. The numerator in Eq.~\eqref{eq:charge_density_response} is important and the evolution Green function in Eq.~\eqref{eq:retarded_evolution_functions} alone is not this susceptibility.
\subsection{Longitudinal evolution Green matrix}
For the sake of completeness, the longitudinal sector needs a matrix propagator. Let $z=-i(\omega+i0^+)$ and $\gamma_k=\Gamma_{s,\alpha}k^\alpha$, with $k>0$ as in Section~\ref{sec:linear_modes}. In the variables $(\delta\epsilon,\delta u^x)$, the retarded inverse of the longitudinal evolution operator is
\begin{equation}
 \mathbf G_R^{\mathrm{long}}(\omega,k)
 =\frac1{z(z+\gamma_k)+c_s^2k^2}
 \begin{pmatrix}
 z+\gamma_k & -ikw_0\\
 -ikc_s^2/w_0 & z
 \end{pmatrix}.
 \label{eq:longitudinal_resolvent}
\end{equation}
Its poles coincide with the longitudinal roots found in Section~\ref{sec:linear_modes} (see Eq.~\eqref{eq:exact_sound_roots}), including the critically damped case. As for the scalar evolution kernels, a physical response function additionally requires the appropriate source coupling. The coupled longitudinal propagator is not a scalar stable probability kernel.
\section{Regularized stable noise and stochastic evolution}
\label{sec:stable_noise}
\subsection{Conservative forcing and a specified noise law}
We add stochastic fluxes to the linear hydro constitutive relations on the homogeneous background as
\begin{equation}
 \nu^\mu=\nu_{\mathrm{det}}^\mu+I_a^\mu,
 \qquad
 \Pi=\Pi_{\mathrm{det}}+I_{\Pi,a},
 \qquad
 \pi^{\mu\nu}=\pi_{\mathrm{det}}^{\mu\nu}+I_a^{\mu\nu},
 \label{eq:stochastic_constitutive_relations}
\end{equation}
which satisfy $u_{0\mu}I_a^\mu=u_{0\mu}I_a^{\mu\nu}=0$, $I_a^{\mu\nu}=I_a^{\nu\mu}$, and $g_{\mu\nu}I_a^{\mu\nu}=0$. They are spatial vector, scalar, and symmetric traceless tensor fields, respectively, in the local rest frame.

To define the stochastic problem without assuming pointwise continuum fields, we work in the periodic box of Section~\ref{sec:fractional_operator} and keep finitely many non-zero Fourier modes, $0<|\mathbf k_{\mathbf n}|\leq\Lambda$. $\Lambda$ is the spatial cutoff and is part of our effective model. Constant density and momentum modes are kept separately and remain conserved. 

Let $\mathsf P_\Lambda$ project onto the retained non-zero modes. Then the real self-adjoint spatial filter will read as
\begin{equation}
 B_{\alpha,\Lambda}
 =A^{(\alpha-2)/4}\, \mathsf P_\Lambda,
 \qquad
 B_{\alpha,\Lambda}^2
 =\mathcal R_\alpha\mathsf P_\Lambda.
 \label{eq:noise_spatial_filter}
\end{equation}
Note that the negative power acts only on the non-zero modes and removing spatially uniform flux noise has no effect on the conserved density evolution because its divergence is zero. 

An explicit family of symmetric stable flux noises is defined by the characteristic functional such as
\begin{equation}
 \begin{aligned}
 &\mathbb E\exp\!\left\{i\int dt\int_Vd^3x\,
 [J_i I_a^i+J_\Pi I_{\Pi,a}+J_{\pi,ij}I_a^{ij}]\right\}\\
 &\quad=\exp\!\left\{-\int dt\int_Vd^3x\,
 \left[\gamma_{n,a}|B_{\alpha,\Lambda}\mathbf J|^a
 +\gamma_{\Pi,a}|B_{\alpha,\Lambda}J_\Pi|^a
 +\gamma_{\pi,a}\|B_{\alpha,\Lambda}J_\pi\|_F^a\right]\right\}.
 \end{aligned}
 \label{eq:stable_flux_characteristic}
\end{equation}
Here, the test functions are real and have compact support in time, $J_\pi$ is symmetric and traceless, $|\mathbf J|$ is the Euclidean vector norm, and $\|J_\pi\|_F^2=J_{\pi,ij}J_{\pi,ij}$. Additionally, the constants $\gamma_{n,a}$, $\gamma_{\Pi,a}$, and $\gamma_{\pi,a}$ are non-negative noise strengths, with units determined by this functional. This method uses isotropic stable laws in the vector and five-dimensional tensor-component spaces, with independent charge, bulk, and shear channels. For $a<2$, components within a sector may not be independent. Disjoint time intervals have independent increments, and the noises themselves are distributions over time.

At finite $L$ and $\Lambda$, this functional defines a finite-dimensional spatial projection of stable random measures for every $0<a\leq2$. The filter is chosen to permit the equilibrium Gaussian matching derived below. Its use for $a<2$ is an additional phenomenological modeling choice and not a generalized fluctuation-dissipation relation. Other spatial filters define different stable-noise models. We note that no continuum or infinite-volume limit is assumed, and the periodic regulator need not preserve arbitrary continuous spatial rotations.

The stochastic conservation equations then become
\begin{equation}
 \begin{aligned}
 \partial_t\delta n+D_\alpha A^{\alpha/2}\delta n
 &=-\partial_iI_a^i,\\
 \partial_t\delta\epsilon+w_0\partial_i\delta u^i&=0,\\
 w_0\partial_t\delta u^i+c_s^2\partial_i\delta\epsilon
 +\partial_i\Pi_{\mathrm{det}}+\partial_j\pi_{\mathrm{det}}^{ji}
 &=-\partial_iI_{\Pi,a}-\partial_jI_a^{ji}.
 \end{aligned}
 \label{eq:stochastic_conservation_equations}
\end{equation}
They are understood in the time-integrated stochastic sense. Since all forcing is a spatial divergence, total charge, energy, and momentum perturbations remain constant in each case.

For a retained Fourier mode, we write $dW_a^i=I_a^i\,dt$ and $dW_a^{ij}=I_a^{ij}\,dt$ for the integrated flux increments. The charge mode and a shear mode with $\mathbf k=k\hat{\mathbf x}$ follow
\begin{equation}
 \begin{aligned}
 d\delta n_{\mathbf k}
 &=-D_\alpha k^\alpha\delta n_{\mathbf k}\,dt-ik_i\,dW_{a,\mathbf k}^i,\\
 dg_{T,\mathbf k}
 &=-\Gamma_\alpha k^\alpha g_{T,\mathbf k}\,dt-ik\,dW_{a,\mathbf k}^{xy},
 \end{aligned}
 \label{eq:stochastic_diffusion_shear_modes}
\end{equation}
where $g_T=w_0 \, \delta u^y$. These complex Fourier equations are shorthand for a real sine-and-cosine system. Their characteristic functions must be defined for real amplitudes, or jointly for the real and imaginary parts. Fourier modes of the stable noise are not generally independent when $a<2$.
\subsection{Gaussian equilibrium matching}
For $a=2$, we assume that
\begin{equation}
 \gamma_{n,2}=\kappa_\alpha,
 \qquad
 \gamma_{\Pi,2}=T_0\zeta_\alpha,
 \qquad
 \gamma_{\pi,2}=2T_0\eta_\alpha.
 \label{eq:gaussian_noise_strengths}
\end{equation}
Now let $C_{\alpha,\Lambda}(\mathbf x-\mathbf y)$ be the kernel of $B_{\alpha,\Lambda}^2$, and let $\mathcal P^{ij,kl}=\tfrac12(\delta^{ik}\delta^{jl}+\delta^{il}\delta^{jk})-\tfrac13\delta^{ij}\delta^{kl}$. Differentiating the Gaussian characteristic functional, Eq.~\eqref{eq:stable_flux_characteristic}, gives
\begin{equation}
 \begin{aligned}
 \mathbb E[I_2^i(t,\mathbf x)I_2^j(t',\mathbf y)]
 &=2\kappa_\alpha\delta^{ij}C_{\alpha,\Lambda}(\mathbf x-\mathbf y)\delta(t-t'),\\
 \mathbb E[I_{\Pi,2}(t,\mathbf x)I_{\Pi,2}(t',\mathbf y)]
 &=2T_0\zeta_\alpha C_{\alpha,\Lambda}(\mathbf x-\mathbf y)\delta(t-t'),\\
 \mathbb E[I_2^{ij}(t,\mathbf x)I_2^{kl}(t',\mathbf y)]
 &=4T_0\eta_\alpha\mathcal P^{ij,kl}
 C_{\alpha,\Lambda}(\mathbf x-\mathbf y)\delta(t-t'),\\
{\rm where} \qquad C_{\alpha,\Lambda}(\mathbf x)
 &=\frac1V\sum_{0<|\mathbf k_{\mathbf n}|\leq\Lambda}
 |\mathbf k_{\mathbf n}|^{\alpha-2}e^{i\mathbf k_{\mathbf n}\cdot\mathbf x}.
 \end{aligned}
 \label{eq:gaussian_flux_covariances}
\end{equation}
We find that the cross-covariances between the three sectors vanish, and the shear normalization gives $\mathcal P^{xy,xy}=1/2$, so the $xy$ stress covariance has a coefficient $2T_0\eta_\alpha$. The spatial factor is nonlocal at $\alpha<2$ and becomes the regularized local covariance for $\alpha=2$, with the uniform flux mode removed.

For homogeneous ensembles with finite second moments, we define the connected spectrum by
\begin{equation}
 \mathbb E[X_{\mathbf k}(t)X_{\mathbf k'}(t)]_c
 =V\delta_{\mathbf k,-\mathbf k'} \, S_X(k,t).
 \label{eq:finite_volume_spectra}
\end{equation}
If the initial fields are independent of future noise, the charge and single-polarization shear spectra satisfy the following
\begin{equation}
 \begin{aligned}
 \partial_tS_n&=-2D_\alpha k^\alpha S_n+2\kappa_\alpha k^\alpha,
 &S_n(k,t)&=\chi+[S_n(k,t_0)-\chi]\, e^{-2D_\alpha k^\alpha(t-t_0)},\\
 \partial_tS_g&=-2\Gamma_\alpha k^\alpha S_g+2T_0\eta_\alpha k^\alpha,
 &S_g(k,t)&=T_0w_0+[S_g(k,t_0)-T_0w_0]\, e^{-2\Gamma_\alpha k^\alpha(t-t_0)}.
 \end{aligned}
 \label{eq:gaussian_spectra_evolution}
\end{equation}
Thus, the equilibrium spectra at the remaining non-zero modes are
\begin{equation}
 S_n^{\mathrm{eq}}=\chi,
 \qquad S_g^{\mathrm{eq}}=T_0w_0,
 \qquad S_\epsilon^{\mathrm{eq}}=T_0^2c_V.
 \label{eq:equilibrium_hydrodynamic_spectra}
\end{equation}
The last result follows from the coupled longitudinal system: the longitudinal stress covariance has coefficient $2T_0(\zeta_\alpha+4\eta_\alpha/3)k^{\alpha-2}$ in momentum space, and the reversible energy-momentum coupling is compatible with these static variances because $c_s^2T_0^2c_V=T_0w_0$. Equivalently, the Gaussian measure proportional to $e^{-\mathcal H_2}$ is invariant on the retained modes at fixed uniform conserved quantities. This statement specifies an equilibrium Gaussian completion of the fractional deterministic theory. The usual local relativistic fluctuating hydrodynamic formulation~\cite{Kapusta:2011gt} is recovered at $\alpha=2$ within the same regulator.

Spatially white flux noise would instead give a charge injection spectrum proportional to $k^2$, and hence a stationary density spectrum proportional to $k^{2-\alpha}$.
This is why the filter in Eq.~\eqref{eq:noise_spatial_filter} is required for the particular Gaussian equilibrium interpretation used here.
\subsection{Exact stable statistics of real modes}
For $0<a<2$, the strengths in Eq.~\eqref{eq:stable_flux_characteristic} remain phenomenological parameters. Second moments of non-degenerate stable fluctuations diverge, so the spectra above are replaced by characteristic functions and suitable fractional moments. To make the normalization explicit, take a retained wave vector along $x$ and a real mode $e_k(\mathbf x)=\sqrt{2/V}\cos(kx)$, with normalization $\int_Ve_k^2 \, d^3 x=1$. Let $X_k=\int_V d^3 x e_k\delta n$ or $X_k=\int_V d^3 x e_k g_T$. The corresponding noise-increment strengths are
\begin{equation}
 b_{n,k}=\gamma_{n,a}\int_Vd^3x\,|B_{\alpha,\Lambda}\boldsymbol\partial e_k|^a,
 \qquad
 b_{g,k}=2^{-a/2}\gamma_{\pi,a}\int_Vd^3x\,|B_{\alpha,\Lambda}\partial_xe_k|^a.
 \label{eq:real_mode_noise_strengths}
\end{equation}
The factor $2^{-a/2}$ comes from the Frobenius norm of the symmetric tensor test function selecting $I_a^{xy}$. For this mode, the common spatial integral equals $k^{a\alpha/2}\int_Vd^3x\,(\sqrt{2/V}|\sin kx|)^a$. In particular, at $a=2$, $b_{n,k}=\kappa_\alpha k^\alpha$ and $b_{g,k}=T_0\eta_\alpha k^\alpha$.

Each real charge or shear mode satisfies
\begin{equation}
 dX_k=-\lambda_kX_k\,dt+dL_k,
 \qquad
 \mathbb E e^{iz[L_k(t+\Delta t)-L_k(t)]}
 =e^{-\Delta t\,b_k|z|^a},
 \label{eq:stable_ou_mode}
\end{equation}
where $\lambda_k=D_\alpha k^\alpha$ or $\Gamma_\alpha k^\alpha$ and $z$ is real with units inverse to $X_k$. This is a marginal mode law and does not assert independence of different modes. For $\lambda_k>0$, independent future noise, and $\Delta t=t-t_0\geq0$, the solution and its characteristic function are
\begin{equation}
 \begin{aligned}
 X_k(t)&=e^{-\lambda_k\Delta t}X_k(t_0)
 +\int_{t_0}^t e^{-\lambda_k(t-s)}\,dL_k(s),\\
 \varphi_k(z,t)&=\varphi_k(e^{-\lambda_k\Delta t}z,t_0)
 \exp[-c_k(t)|z|^a],\\
 c_k(t)&=\frac{b_k}{a\lambda_k}
 \left(1-e^{-a\lambda_k\Delta t}\right).
 \end{aligned}
 \label{eq:stable_mode_solution}
\end{equation}
The exponent follows by integrating $b_k|e^{-\lambda_k(t-s)}z|^a$ over the independent noise increments. The first factor retains the initial statistics, so the full finite-time law need not be stable. Its stationary marginal is
\begin{equation}
 \varphi_k^{\mathrm{stat}}(z)
 =\exp\!\left[-\frac{b_k}{a\lambda_k}|z|^a\right].
 \label{eq:stationary_stable_mode}
\end{equation}
For $a<2$ and $b_k>0$, this stationary marginal has infinite variance. Therefore, it does not realize the finite-susceptibility Gaussian equilibrium of the preceding subsection. 

For the noise-driven contribution $Y_k(t)=X_k(t)-e^{-\lambda_k\Delta t}X_k(t_0)$ and $0<q<a<2$,
\begin{equation}
 \mathbb E|Y_k(t)|^q
 =C_{a,q}\,[c_k(t)]^{q/a},
 \qquad
 C_{a,q}
 =\frac{2^q\Gamma((1+q)/2)\Gamma(1-q/a)}
 {\sqrt\pi\,\Gamma(1-q/2)}.
 \label{eq:stable_fractional_moments}
\end{equation}
For $a=2$, the noise-driven contribution is Gaussian with variance $2c_k(t)$ and has finite moments of every positive order. The existence of moments of the full $X_k(t)$ additionally depends on its initial distribution. Spatial regularization makes the mode and spatially resolved fields well-defined. It does not make the amplitude variance of an exact non-degenerate stable law finite.
\subsection{Spatial statistics}
For a real test function $f$, we define $\Phi_t[f]=\mathbb E\exp[i\int_V f(\mathbf x)\delta n(t,\mathbf x)d^3x]$ and $U_s=\exp[-D_\alpha A^{\alpha/2}s]$. On the available subspace, including the separately conserved constant mode, the charge characteristic functional evolves as
\begin{equation}
 \Phi_t[f]
 =\Phi_{t_0}[U_{t-t_0}f]
 \exp\!\left[-\gamma_{n,a}\int_{t_0}^t ds\int_Vd^3x\,
 \left|B_{\alpha,\Lambda}\boldsymbol\partial U_{t-s}f\right|^a\right].
 \label{eq:charge_characteristic_evolution}
\end{equation}
This follows by integrating the conservative noise against $f$ and moving the gradient onto the test function. It determines joint characteristic functions by choosing $f$ as a linear combination of observation windows. Fractional moments of spatial increments and codifferences~\cite{Wy_oma_ska_2015} can then be constructed without introducing a divergent covariance.
\section{Bjorken expansion and rapidity-dependent charge fluctuations}
\label{sec:bjorken_application}
\subsection{Background and conserved fluctuation variable}
We consider charge fluctuations on a prescribed, transversely homogeneous Bjorken background in Milne coordinates $(\tau,x,y,\eta)$, with $\tau\geq\tau_0>0$ and $u_0^\mu=(1,0,0,0)$. We take the background to be neutral and charge-conjugation symmetric. For definiteness, its temperature follows ideal Bjorken evolution,
\begin{equation}
 \frac{d\bar\epsilon}{d\tau}=-\frac{\bar\epsilon+\bar P}{\tau},
 \qquad \bar\mu=\bar n=0,
 \qquad \bar P=P(\bar\epsilon,0).
 \label{eq:ideal_bjorken_background}
\end{equation}
Only the charge perturbation is acted on by the fractional operator. The background coefficients are $\chi(\tau)$, $\kappa_\alpha(\tau)$, and $D_\alpha(\tau)=\kappa_\alpha(\tau)/\chi(\tau)$. Charge fluctuations decouple from energy and velocity at linear order by the symmetry assumptions of Section~\ref{sec:conventions}.

For a fixed transverse area $A_\perp$ with periodic boundaries, we define the average $\overline{\delta n}=A_\perp^{-1}\int_{A_\perp}d^2x_\perp\,\delta n$ and the conserved fluctuation variable as
\begin{equation}
 q(\tau,\eta)=\tau \, \overline{\delta n}(\tau,\eta),
 \qquad
 \delta Q=A_\perp\int d\eta\,q(\tau,\eta).
 \label{eq:rapidity_charge_variable}
\end{equation}
Here, $q$ is the charge perturbation per unit rapidity and transverse area. Transverse averaging picks the zero transverse wave number. All currents below refer to this averaged sector, for which conservation looks like $\partial_\tau(\tau\overline{\delta n})+\partial_\eta(\tau\overline{\nu^\eta})=0$.

Using the intrinsic operator $A_\tau=-\tau^{-2}\partial_\eta^2$ on this sector, we define the deterministic coordinate current as
\begin{equation}
 \overline{\nu^\eta_{\mathrm{det}}}
 =-\kappa_\alpha(\tau)A_\tau^{(\alpha-2)/2}
 \frac1{\tau^2}\partial_\eta
 \left(\frac{\overline{\delta n}}{\chi(\tau)}\right),
 \qquad
 \mathcal I_a\equiv\tau\overline{I_a^\eta}
 =\overline{I_a^{\hat\eta}}.
 \label{eq:bjorken_charge_current}
\end{equation}
The hatted component is measured in the orthonormal longitudinal direction. The negative power acts on the spatial derivative, with the zero-mode prescription of Section~\ref{sec:fractional_operator}. The resulting equations then become
\begin{equation}
 \begin{aligned}
 \partial_\tau\overline{\delta n}+\frac{\overline{\delta n}}\tau
 +\frac{D_\alpha(\tau)}{\tau^\alpha}
 \left(-\partial_\eta^2 \right)^{\alpha/2}\overline{\delta n}
 &=-\frac1\tau\partial_\eta\mathcal I_a,\\
 \partial_\tau q
 +\frac{D_\alpha(\tau)}{\tau^\alpha} \left(-\partial_\eta^2\right)^{\alpha/2}q
 &=-\partial_\eta\mathcal I_a.
 \end{aligned}
 \label{eq:bjorken_conservative_equations}
\end{equation}
Here, the density equation contains the expansion dilution term, which disappears only in the rescaled variable $q$.
\subsection{Deterministic rapidity propagation}
For the stochastic problem, we use a periodic rapidity interval of dimensionless length $Y$ and a fixed finite set of modes $0<|k_m|\leq K_\eta$, where $k_m=2\pi m/Y$. The uniform mode is kept separate. Our convention is $q(\eta)=Y^{-1}\sum_m e^{ik_m\eta}q_m$, with $q_m=\int_0^Yd\eta\,e^{-ik_m\eta}q(\eta)$. The physical wave numbers $|k_m|/\tau$ must remain within the applicability range throughout the evolution.

We introduce
\begin{equation}
 \lambda_m(\tau)=D_\alpha(\tau)\frac{|k_m|^\alpha}{\tau^\alpha},
 \qquad
 \mathcal T_\alpha(\tau,s)=\int_s^\tau\frac{D_\alpha(v)}{v^\alpha}\,dv,
 \qquad
 G_m(\tau,s)=\exp[-|k_m|^\alpha\mathcal T_\alpha(\tau,s)],
 \label{eq:bjorken_propagator}
\end{equation}
where $\mathcal T_\alpha$ is a accumulated damping which is dimensionless and non-negative for $\tau\geq s$ and $D_\alpha\geq0$. Without noise, they are
\begin{equation}
 q_m(\tau)=G_m(\tau,\tau_0)q_m(\tau_0),
 \qquad
 \overline{\delta n}_m(\tau)
 =\frac{\tau_0}{\tau}G_m(\tau,\tau_0)\overline{\delta n}_m(\tau_0).
 \label{eq:bjorken_deterministic_solution}
\end{equation}
For constant diffusivity $D_\alpha$, the integral becomes\footnote{
For conformal equation of state, $D_\alpha \propto T^{1-\alpha}$, $\kappa_\alpha \propto T^{4-\alpha}$, and $\eta_\alpha \propto T^{5-\alpha}$ and hence $D_\alpha(\tau) = D_{\alpha,0}(\tau/\tau_0)^{(\alpha-1)/3}$, giving
\begin{equation}
 \mathcal T_\alpha(\tau,\tau_0)
 =\begin{cases}
 D_{\alpha,0} \tau_0^{1-\alpha} \dfrac{(\tau/\tau_0)^{2(1-\alpha)/3}-1}{2(1-\alpha)/3},&\alpha\neq1,\\[6pt]
 D_1\ln(\tau/\tau_0),&\alpha=1.
 \end{cases}\nonumber
\end{equation}
}
\begin{equation}
 \mathcal T_\alpha(\tau,\tau_0)
 =\begin{cases}
 D_\alpha\dfrac{\tau^{1-\alpha}-\tau_0^{1-\alpha}}{1-\alpha},&\alpha\neq1,\\[6pt]
 D_1\ln(\tau/\tau_0),&\alpha=1.
 \end{cases}
 \label{eq:constant_bjorken_diffusivity}
\end{equation}
In particular, $G_m=(\tau_0/\tau)^{D_1|k_m|}$ when $\alpha=1$. 
For constant $D_\alpha$ and $\alpha>1$, the accumulated damping remains finite as $\tau\to\infty$. With time-dependent coefficients, this behavior is determined by convergence of Eq.~\eqref{eq:bjorken_propagator}.

On the infinite rapidity line, the inverse Fourier transform of $\exp[-|k_\eta|^\alpha\mathcal T_\alpha]$ is a one-dimensional stable propagation kernel for $\alpha<2$ and a Gaussian for $\alpha=2$. The finite-mode kernel is instead a Fourier sum and need not be positive.
\subsection{Conservative noise in Milne coordinates}
We now extend the spatial-filter prescription of Section~\ref{sec:stable_noise} to each constant-$\tau$ slice. Let $\mathsf P_{K_\eta}$ project onto the retained non-zero rapidity modes, and define
\begin{equation}
 B_\tau=A_\tau^{(\alpha-2)/4}\, \mathsf P_{K_\eta},
 \qquad
 B_\tau e^{ik_m\eta}
 =\left(\frac{|k_m|}{\tau}\right)^{(\alpha-2)/2}e^{ik_m\eta},
 \quad(0<|k_m|\leq K_\eta).
 \label{eq:bjorken_noise_filter}
\end{equation}
For a real test $J$ with compact proper-time support, we specify the averaged longitudinal flux by
\begin{equation}
 \mathbb E e^{i\int d\tau\,d\eta\,J\mathcal I_a}
 =\exp\!\left[-\int d\tau\,\gamma_{n,a}(\tau)
 (A_\perp\tau)^{1-a}
 \int_0^Yd\eta\,|B_\tau J|^a\right].
 \label{eq:bjorken_noise_characteristic}
\end{equation}
This construction assumes independent stable noise increments with control measure proportional to the invariant four-volume before transverse averaging. Indeed, a test coupled to the averaged physical current corresponds to the local test $J/(A_\perp\tau)$ under the measure $d\tau\,\tau d\eta\,d^2x_\perp$, giving the factor $(A_\perp\tau)^{1-a}$. The homogeneous transverse filter leaves the zero-transverse-wave-number sector invariant. Thus this factor follows from the given reduction approach and it is not inferred by replacing Cartesian coordinates in a flat-coordinate white-noise correlator. The strength $\gamma_{n,a}(\tau)$ is an additional phenomenological input for $a<2$.

We assume positive $\chi$ and coefficients for which the deterministic damping integrals and stochastic characteristic exponents are finite on every finite interval considered. Smooth finite coefficients on such intervals suffice and the finite spatial cutoff alone does not impose temporal integrability.

Writing $d\mathcal W_{a,m}=\mathcal I_{a,m}\,d\tau$, the mode equation and solution are
\begin{equation}
 \begin{aligned}
 dq_m&=-\lambda_m(\tau)q_m\,d\tau-ik_m\,d\mathcal W_{a,m},\\
 q_m(\tau)&=G_m(\tau,\tau_0)q_m(\tau_0)
 -ik_m\int_{\tau_0}^\tau G_m(\tau,s)\,d\mathcal W_{a,m}(s).
 \end{aligned}
 \label{eq:bjorken_stochastic_solution}
\end{equation}
The zero mode has neither damping nor stochastic forcing. Therefore $q_0$, and hence the total charge perturbation $\delta Q=A_\perp q_0$, is conserved in each case.
\subsection{Gaussian rapidity spectra}
For $a=2$, choosing $\gamma_{n,2}(\tau)=\kappa_\alpha(\tau)$ corresponds to instantaneous local-equilibrium matching on the given background. If $\xi_m=-ik_m\mathcal I_{2,m}$ denotes the forcing of $q_m$, Eq.~\eqref{eq:bjorken_noise_characteristic} gives, for retained non-zero modes,
\begin{equation}
 \mathbb E[\xi_m(\tau)\xi_n(\tau')]
 =2Y\delta_{m,-n}\mathcal Q_m(\tau)\delta(\tau-\tau'),
 \qquad
 \mathcal Q_m(\tau)
 =\frac{\kappa_\alpha(\tau)}{A_\perp}
 \tau^{1-\alpha}|k_m|^\alpha.
 \label{eq:bjorken_gaussian_injection}
\end{equation}
The factor $1/(A_\perp\tau)$ from the invariant-volume noise normalization combines with $B_\tau^2$ and the two rapidity derivatives to produce this result.

For a rapidity-translation-invariant ensemble with finite initial second moments and initial data independent of future noise, specify
\begin{equation}
 \mathbb E[q_m(\tau)q_n(\tau)]_c
 =Y\delta_{m,-n}S_q(k_m;\tau),
 \qquad
 C_q(\Delta\eta;\tau)
 =\frac1Y\sum_m e^{ik_m\Delta\eta}S_q(k_m;\tau).
 \label{eq:rapidity_spectrum_definition}
\end{equation}
Then the spectrum obeys
\begin{equation}
 \begin{aligned}
 \partial_\tau S_q(k_m;\tau)
 &=-2\lambda_m(\tau)S_q(k_m;\tau)+2\mathcal Q_m(\tau),\\
 S_q(k_m;\tau)
 &=G_m(\tau,\tau_0)^2S_q(k_m;\tau_0)
 +2\int_{\tau_0}^\tau ds\,G_m(\tau,s)^2\mathcal Q_m(s).
 \end{aligned}
 \label{eq:rapidity_spectrum_evolution}
\end{equation}
The first term propagates the initial correlations. The second accounts for noise generated throughout the expansion. The density spectrum is $S_{\overline{\delta n}}=S_q/\tau^2$. If the total charge is fixed across the ensemble, $S_q(0;\tau)=0$, otherwise the initial zero-mode variance is conserved.

The instantaneous local-equilibrium target for each retained non-zero mode is~\footnote{Note that for the conformal equation of state $S_{q,\mathrm{loc}}$ is constant and hence $\partial_\tau\Delta S_m
 =-2\lambda_m\Delta S_m$.}
\begin{equation}
 S_{q,\mathrm{loc}}(\tau)=\frac{\tau\chi(\tau)}{A_\perp},
 \qquad
 \mathcal Q_m=\lambda_m S_{q,\mathrm{loc}},
 \qquad
 \partial_\tau\Delta S_m
 =-2\lambda_m\Delta S_m-\partial_\tau S_{q,\mathrm{loc}},
 \label{eq:expanding_equilibrium_target}
\end{equation}
where $\Delta S_m=S_q(k_m;\tau)-S_{q,\mathrm{loc}}(\tau)$. The target follows from the local charge fluctuations in a physical volume element $A_\perp\tau d\eta$. It is not generally a solution of the evolving spectrum equation since expansion changes $\tau\chi(\tau)$. Therefore, Gaussian noise matched locally to the dissipation does not imply exact instantaneous equilibration.

The factor $\exp[-2|k_m|^\alpha\mathcal T_\alpha]$ characterizes the deterministic contribution only. The full rapidity correlation profile depends on the initial spectrum, the time-dependent coefficients, and the integrated noise term. 
\subsection{Stable-noise observables}
For $0<a<2$, we use real mode amplitudes, $e_m(\eta)=\sqrt{2/Y}\cos(k_m\eta)$, and characteristic functions, $X_m=\int_0^Yd\eta\,e_mq$. The instantaneous stable increment strength and accumulated characteristic exponent are
\begin{equation}
 \begin{aligned}
 b_m(s)&=\gamma_{n,a}(s)(A_\perp s)^{1-a}
 \int_0^Yd\eta\,|B_s\partial_\eta e_m|^a,\\
 c_m(\tau)&=\int_{\tau_0}^\tau ds\,b_m(s)|G_m(\tau,s)|^a,\\
 \varphi_m(z;\tau)
 &=\varphi_m(G_m(\tau,\tau_0)z;\tau_0)
 \exp[-c_m(\tau)|z|^a].
 \end{aligned}
 \label{eq:bjorken_stable_mode_statistics}
\end{equation}
Here, $z$ is real and the initial state is independent of future noise. For the noise-driven contribution, the fractional moments are $C_{a,p}[c_m(\tau)]^{p/a}$ for $0<p<a$, with $C_{a,p}$ given in Eq.~\eqref{eq:stable_fractional_moments} of Section~\ref{sec:stable_noise}. At $a=2$, $b_m=\mathcal Q_m$, and twice the accumulated exponent reproduces the noise contribution to Eq.~\eqref{eq:rapidity_spectrum_evolution}. We do not assume stationary distribution for the expanding system.

Let $U(\tau,s)$ be the deterministic rapidity propagator with Fourier multiplier $G_m(\tau,s)$, and define $\Phi_\tau[f]=\mathbb E\exp[i\int_0^Y f q\,d\eta]$ for real tests on the retained subspace. Then
\begin{equation}
 \Phi_\tau[f]
 =\Phi_{\tau_0}[U(\tau,\tau_0)f]
 \exp\!\left[-\int_{\tau_0}^\tau ds\,\gamma_{n,a}(s)(A_\perp s)^{1-a}
 \int_0^Yd\eta\,|B_s\partial_\eta U(\tau,s)f|^a\right].
 \label{eq:bjorken_joint_characteristic}
\end{equation}
Smooth observation windows can be projected onto this subspace. With a specified periodic window $W_\ell$ normalized to a unit integral, we define
\begin{equation} q_\ell(\eta)=\int_0^Yd\eta'\,W_\ell(\eta-\eta')q(\eta'),
 \qquad
 F_p(\eta,\Delta\eta;\tau)
 =\mathbb E|q_\ell(\tau,\eta+\Delta\eta)-q_\ell(\tau,\eta)|^p,
 \quad 0<p<a.
 \label{eq:rapidity_fractional_structure_function}
\end{equation}
At fixed regulators, these moments are finite for deterministic initial data or an initial law with the required finite $p$th moments. They measure increments rather than covariances and need not vanish for independent separated variables.

For two real windowed observables $X$ and $Y$ with the same units, a scaled codifference is
\begin{equation}
 \mathcal D_z(X,Y)
 =\frac1{z^2}\left[
 \log\mathbb E e^{iz(X-Y)}
 -\log\mathbb E e^{izX}
 -\log\mathbb E e^{-izY}\right],
 \qquad z\neq0.
 \label{eq:scaled_codifference}
\end{equation}
The parameter $z$ has inverse-observable units and is part of the observable definition. The logarithms use the branch continuous from $z=0$ wherever the characteristic functions do not vanish. For jointly Gaussian variables, $\mathcal D_z$ equals their covariance, $\mathcal D_z={\rm Cov}(X,Y)$. For jointly stable variables, the characteristic functions are non-vanishing, and this statistic remains defined when the covariance diverges. For general non-Gaussian laws, it can, in general, depend on $z$.
\section{Summary}
\label{sec:concl}
We have formulated a linear phenomenological description of relativistic hydrodynamic fluctuations involving fractional spatial transport and symmetric stable stochastic forcing. By introducing dissipation and noise into the relevant fluxes, the approach ensures the conservation of charge and energy-momentum. The main feature of this description is the distinction between the transport exponent $\alpha$, which governs spatial relaxation, and the stability index $a$, which determines the amplitude statistics of the forcing. These two parameters correspond to different physical inputs.

For a homogeneous neutral background, the fractional constitutive relations give rise to explicit expressions for the charge, shear, and sound modes. The charge and transverse momentum relax at rates proportional to $|\mathbf{k}|^\alpha$, whereas in the longitudinal sector, the infrared behavior depends on the balance between acoustic propagation and fractional attenuation. When the wave number is sufficiently small, sound is only weakly damped if $\alpha > 1$, however, in the case where $\alpha=1$ the situation depends on the attenuation coefficients, and for $\alpha<1$ the formal infrared modes are overdamped. This latter case also lies outside the range of a uniformly small long-wavelength constitutive correction. Thus, the linear spectrum both describes the model's response and serves as a criterion for judging its hydrodynamic interpretation.

The analysis of the stochastic process separates the issue of equilibrium matching from that of the amplitude law. In the case of the Gaussian sector, the specified local quadratic equilibrium measure implies a flux covariance that is associated with the fractional dissipative operator. Generally, spatially white flux noise results in a different stationary spectrum. When $a<2$, the exact stable laws have infinite variance, and their evolution is described by means of characteristic functions and functionals instead of covariance equations. At a finite spatial resolution, these results give rise to mode distributions, existing fractional moments, and codifference observables. The uniform conserved modes remain unaltered in each case. 

When using a Bjorken background, the charge sector can be described in terms of charge per unit spacetime rapidity. The way in which it evolves separates dilution from fractional relaxation and, at the same time, keeps both the initial fluctuations that have been propagated and the noise that has been accumulated during expansion. Specifically, even if the Gaussian noise is matched to an instantaneous local equilibrium target, it does not mean that the evolving spectrum follows that target. The stable characteristic functional allows this kind of analysis to be extended to rapidity window observables without it being necessary to have a finite variance. These observables refer to the fluid fields and in order to compare them with particle correlations, it would be necessary to convert them to particles, apply thermal smearing, and take into account the experimental acceptance.

The infrared behavior also limits the scope of the constitutive prescription. Although the conserved-density relaxation rates vanish at small wave number, the effective transport coefficients diverge for $\alpha<2$. The negative spatial powers used here do not act on the uniform expansion and shear of the Bjorken background. Our expanding calculation consequently concerns charge fluctuations on a prescribed ideal flow. An infrared-regularized operator such as $(A+m^2)^{(\alpha-2)/2}$ would make the response to uniform scalar gradients finite and recover ordinary diffusive scaling at wavelengths much larger than $m^{-1}$. We leave this analysis for the future.

These results concern regulated linear evolution on the specified backgrounds. The instantaneous spatial tails of the continuum kernels make it impossible to interpret the theory as a microscopically causal one, and stability in the rest frame does not by itself imply stability under arbitrary boosts~\cite{Bhattacharyya:2025hjs,Gavassino:2026klp,Abbasi:2026nqb}. Furthermore, spatial regularization leaves the unbounded amplitude tails of the exact stable noise unchanged. For these reasons, any physical application of these laws must specify a range of scales and fluctuation amplitudes. A useful next step would be to investigate how finite-speed transport or changes in fluctuation amplitudes affect the response and statistical observables, and to determine whether an intermediate regime still exhibits the scaling observed here.
\begin{acknowledgments}
We acknowledge the Galileo Galilei Institute for Theoretical Physics, Florence, for its hospitality during the workshop ``Foundations and Applications of Relativistic Hydrodynamics (14 Apr -- 16 May 2025)'' where the idea of this project was initiated. R.S. acknowledges the support of the Humboldt research fellowship for postdocs from the Alexander von Humboldt Foundation and COST Actions EXPAND CA24149 \& SHARP CA24159 supported by COST (European Cooperation in Science and Technology) and thanks Koichi Murase, Sören Schlichting, and WPCF 2026 conference participants for fruitful discussions. M. Cs. thanks the support of the NKFIH grants NKKP ADVANCED 152097 and
2026-4.1.1-MISSZIOK-2026-00005.

We acknowledge the use of AI tools Claude Opus 5.5 (Anthropic) and ChatGPT-6.2 Astra (OpenAI), for cross-checking the calculations and for proof-reading the manuscript. The authors take full responsibility for the content of the manuscript.
\end{acknowledgments}
\bibliography{pv_ref}{}
\bibliographystyle{utphys}
\end{document}